\documentclass{optica-article}
\DeclareUnicodeCharacter{FF1A}{:}

\journal{opticajournal} 

\articletype{Research Article}

\usepackage{tikz}
\usetikzlibrary{arrows.meta,positioning,calc}

\usepackage{graphicx}
\usepackage{subcaption}
\usepackage{graphbox}

\usepackage[normalem]{ulem}
\DeclareRobustCommand{\erase}{%
    \bgroup
    \markoverwith{\textcolor{red}{\rule[.5ex]{2pt}{0.4pt}}}%
    \ULon
}

\begin{document}

\title{Physics-constrained video reconstruction for spike cameras}

\author{Hiroki Arima,\authormark{1} Felipe Guzmán,\authormark{2} and Ryoichi Horisaki,\authormark{2,*}}

\address{\authormark{1}Department of Mathematical Engineering and Information Physics, Faculty of Engineering, The University of Tokyo, 7-3-1 Hongo, Bunkyo-ku, Tokyo 113-8656, Japan\\
\authormark{2}Department of Information Physics and Computing, Graduate School of Information Science and Technology, The University of Tokyo, 7-3-1 Hongo, Bunkyo-ku, Tokyo 113-8656, Japan}

\email{\authormark{*}horisaki@g.ecc.u-tokyo.ac.jp} 


\begin{abstract*}
Spike cameras are neuromorphic vision sensors that achieve extremely high temporal resolution with low-cost hardware.
However, reconstructing continuous intensity videos from binary spike streams remains a challenging inverse problem because of the non-differentiable thresholding process involved in spike generation.
To address this issue, we derive differentiable interval constraints directly from the observed spike stream based on the spike-generation model and reconstruct videos using gradient-based optimization with sparsity regularization.
By placing the spike-generation physics directly in the reconstruction loop, the proposed method is training-free, avoiding the overhead and data dependence associated with learning-based approaches.
Experiments on publicly available benchmark sequences comprising simulated and experimentally captured data demonstrate the effectiveness and advantages of the proposed method for spike-to-video reconstruction.
\end{abstract*}

\section{Introduction}
In recent years, there has been growing demand for imaging systems with high temporal resolution across a wide range of applications, from industrial automation and robotic vision to the observation of ultrafast transient phenomena~\cite{gu_highspeed, liang_ultrafast, application_latest}.
Conventional frame-based cameras, however, sample dynamic scenes at discrete frame intervals and integrate photo-generated signals over a finite exposure time.
Consequently, rapid temporal variations may be missed or temporally averaged, resulting in motion blur and loss of temporal detail~\cite{motion_blur, exposure_tradeoff}.
Increasing the frame rate can alleviate these limitations, but generally requires specialized high-speed imaging hardware and substantially increases system cost~\cite{camera_cost}.

Neuromorphic vision sensors, inspired by the operating principles of the human retina, have emerged as an alternative to conventional frame-based cameras~\cite{neuromorphic}.
Event cameras are among the most widely studied neuromorphic vision sensors.
They can be regarded as differential-type sensors that monitor temporal changes in light intensity and generate events only when the change exceeds a predefined threshold~\cite{DVS, Yan_eventcamera}.
This sensing mechanism provides high temporal resolution while avoiding the redundant acquisition of unchanged visual information, making event cameras attractive for a wide range of high-speed imaging applications in optics, including computational imaging~\cite{event_microscopy, asynHDR,  eventLFM, event_tracking, noise2img, event_holography, event_psf, event_hyperspectral_imaging}.

Alongside differential-type sensors such as event cameras, integral-type sensors such as spike cameras have emerged as a complementary neuromorphic sensing paradigm capable of capturing visual information not only from highly dynamic scenes but also from static or slowly varying scenes~\cite{spike_camera, spike_stream, spike_TFP_TFI}.
Because spike cameras continuously integrate the incident photogenerated signal, rather than responding to temporal intensity changes as event cameras do, they can retain visual information even when such changes are small, with each pixel emitting a binary spike when the integrated signal reaches a predefined threshold.
In addition, spike cameras can operate at extremely high temporal sampling rates; for example, a spike-camera implementation using conventional CMOS technology has demonstrated a sampling rate of 40~kHz~\cite{spike_TFP_TFI}.
These characteristics make spike cameras promising for high-temporal-resolution imaging over a broad range of scene dynamics~\cite{application, spike_drive, spike_survey}.

Spike-to-video reconstruction aims to recover high-temporal-resolution intensity videos from spike streams and is essential for subsequent visual analysis and perception.
A variety of non-learning-based spike-to-video methods have been developed.
Classical methods, such as texture from inter-spike interval~(TFI) and texture from playback~(TFP), estimate incident intensity from inter-spike intervals or spike counts within temporal windows~\cite{TFP_TFI}.
Subsequent approaches have incorporated neuroscience-inspired temporal models~\cite{TVS, STP, TFMDSTP}, motion information~\cite{MAF, MAHTF, BALI, CFSR}, and probabilistic modeling with statistical priors~\cite{bayes}.
Despite their methodological differences, many of these approaches follow an intensity-estimate-first strategy, in which an intermediate intensity estimate is first derived from the spike stream and subsequently reconstructed or refined.
In this framework, reconstruction is therefore mediated by an intensity surrogate rather than directly constrained by the observed spike-generation process.

Data-driven spike-to-video approaches have also been extensively investigated to improve reconstruction quality.
Supervised methods learn a direct mapping from spike streams to intensity videos and have achieved high reconstruction performance~\cite{spk2imgnet, WGSE, SSIR, BSF, STIR, spk2imgmamba, spikegen}.
Self-supervised approaches alleviate the need for paired ground-truth data, while still relying on data-driven model optimization~\cite{SSML, SSJR}.
More recently, zero-shot reconstruction has been explored by combining an intermediate spike-rate surrogate with a pretrained generative prior and measurement-consistency guidance~\cite{spikediff}.
Although these data-driven approaches can provide strong reconstruction performance, they inevitably involve either model training or dependence on learned priors, introducing learning-related overhead and potential dependence on external data.

These considerations motivate a physics-constrained formulation that reconstructs the latent intensity sequence directly from the observed spike stream, without an intermediate intensity surrogate or a learned reconstruction prior.
The main difficulty is the non-differentiable hard threshold in the integrate-and-fire process, which prevents direct gradient propagation through the binary spike output.
Inspired by hinge-type reformulations of thresholded event measurements~\cite{event_psf}, we derive differentiable interval constraints on the cumulative input voltage from the observed spike sequence and formulate a spike-consistency loss that penalizes violations of the physically admissible intervals.
To reconstruct the latent intensity sequence, we optimize the cumulative input voltage sequence, including the unknown initial residual voltage, with sparsity regularization.
This physics-in-the-loop formulation enables training-free spike-to-video reconstruction without task-specific training data or pretrained reconstruction models, offering a flexible approach for high-speed machine vision and other imaging applications where representative training data are difficult to obtain.

\section{Method}
\subsection{Forward model}

\begin{figure}[htbp]
\centering
  \begin{subfigure}[b]{0.95\textwidth}
    \centering
    \includegraphics[width=\linewidth]{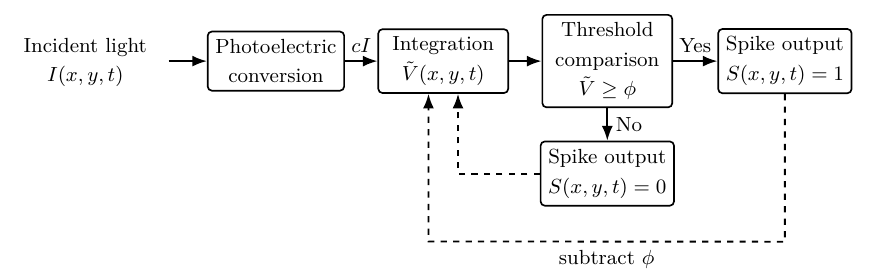}
    \caption{}
    \label{fig:model_sub1}
  \end{subfigure}
  
  \vspace{3mm}
  
  \begin{subfigure}[b]{0.7\textwidth}
    \centering
    \includegraphics[width=\linewidth]{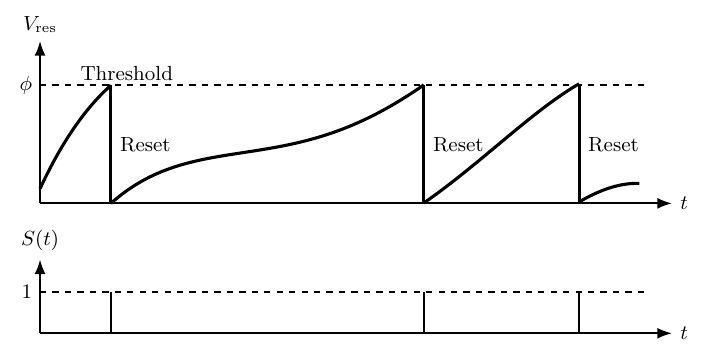}
    \caption{}
    \label{fig:model_sub2}
  \end{subfigure}
\caption{
Operating principle of a spike camera.
\subref{fig:model_sub1}~Each pixel continuously converts incident light into an electrical signal and integrates it over time.
When the accumulated voltage reaches the threshold~$\phi$, a binary spike~$S=1$ is generated.
After spike generation, the threshold voltage~$\phi$ is subtracted from the accumulated voltage.
\subref{fig:model_sub2}~Illustration of the integrate-and-fire process and the corresponding binary spike stream.}
\label{fig:spike_camera_principle}
\end{figure}

We formulate the forward model of a spike camera based on the per-pixel integrate-and-fire process illustrated in Fig.~\ref{fig:model_sub1}.
In a spike camera, each pixel continuously integrates the incident light and generates a binary spike when the accumulated voltage reaches a predefined threshold.
Let $I(x,y,t)$ denote the light intensity at pixel~$(x,y)$ and discrete time~$t$.
The voltage increment~$\Delta V(x,y,t)$ during one clock interval is modeled as
\begin{equation}
\Delta V(x,y,t)
=
c I(x,y,t),
\end{equation}
where $c$ denotes the conversion rate from light intensity to accumulated voltage.
The accumulated voltage~$\tilde{V}(x,y,t)$ immediately before the spike decision at time~$t$ is given by
\begin{equation}
\tilde{V}(x,y,t)
=
V_{\mathrm{res}}(x,y,t-1)
+
cI(x,y,t),
\end{equation}
where $V_{\mathrm{res}}(x,y,t-1)$ denotes the residual voltage carried over from the previous time step.

The binary spike output~$S(x,y,t)$ is defined as
\begin{equation}
S(x,y,t)
=
\begin{cases}
1 & \text{if}~~\tilde{V}(x,y,t) \geq \phi,\\
0 & \text{if}~~\tilde{V}(x,y,t) < \phi.
\end{cases}
\end{equation}
where $\phi$ denotes the spike-generation threshold.
We assume that the clock interval is sufficiently short that at most one spike is generated at each pixel within one interval.
After spike generation, the residual voltage~$V_{\mathrm{res}}(x,y,t)$ is given by
\begin{equation}
V_{\mathrm{res}}(x,y,t)
=
\tilde{V}(x,y,t)
-
S(x,y,t)\phi.
\end{equation}
Accordingly, the residual voltage satisfies
\begin{equation}
0
\leq
V_{\mathrm{res}}(x,y,t)
<
\phi.
\end{equation}
The corresponding temporal evolution of the accumulated voltage and the resulting binary spike stream are illustrated in Fig.~\ref{fig:model_sub2}.

\subsection{Inverse problem}
\label{inverse_problem}
We formulate spike-to-video reconstruction as a physics-constrained inverse problem based on the forward model described in the preceding subsection.
Given an observed spike stream~$S(x,y,t)$ for discrete time steps~$t=1,\ldots,T$, our goal is to recover the latent intensity video sequence~$I(x,y,t)$ that is physically consistent with the spike-generation process.
Let~$N(x,y,t)$ denote the cumulative number of spikes observed at pixel~$(x,y)$ up to discrete time~$t$:
\begin{equation}
N(x,y,t)
=
\sum_{i=1}^{t} S(x,y,i),
\end{equation}
with~$N(x,y,0)=0$.

The residual voltage immediately before the first time step~$t=1$ is unobservable.
We denote this unknown initial residual voltage by~$V_0(x,y)=V_{\mathrm{res}}(x,y,0)$.
The cumulative input voltage~$V_{\mathrm{cum}}(x,y,t)$, including the initial residual voltage, is defined as
\begin{equation}
V_{\mathrm{cum}}(x,y,t)
=
V_0(x,y)
+
c\sum_{i=1}^{t} I(x,y,i),
\end{equation}
with~$V_{\mathrm{cum}}(x,y,0)=V_0(x,y)$.
Because a voltage equal to the threshold~$\phi$ is subtracted each time a spike is generated, the residual voltage at time~$t$ is given by
\begin{equation}
V_{\mathrm{res}}(x,y,t)
=
V_{\mathrm{cum}}(x,y,t)
-
N(x,y,t)\phi.
\end{equation}
Using the residual-voltage condition
$0 \leq V_{\mathrm{res}}(x,y,t) < \phi$
derived from the forward model, we obtain
\begin{equation}
N(x,y,t)\phi
\leq
V_{\mathrm{cum}}(x,y,t)
<
\left[N(x,y,t)+1\right]\phi.
\label{eq_vcum}
\end{equation}
Thus, the observed cumulative spike count directly constrains the cumulative input voltage to a physically admissible interval.

\begin{figure}[t]
\centering
\includegraphics[width=13cm]{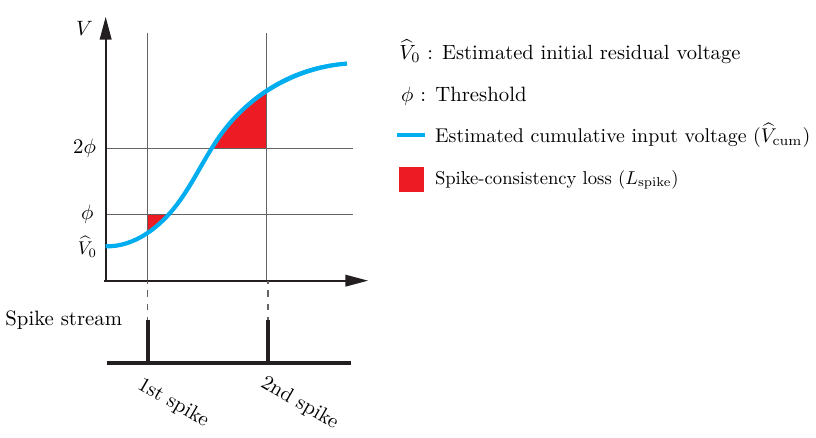}
\caption{
Illustration of the proposed spike-consistency loss.
The observed cumulative spike count~$N(x,y,t)$ defines the physically admissible interval between
$N(x,y,t)\phi$ and $\left[N(x,y,t)+1\right]\phi$ for the estimated cumulative input voltage~$\widehat{V}_{\mathrm{cum}}(x,y,t)$.
Hinge-type penalties are applied when~$\widehat{V}_{\mathrm{cum}}(x,y,t)$ falls outside this interval.
}
\label{fig:spike-consistency_loss}
\end{figure}

We directly optimize the estimated cumulative input voltage~$\widehat{V}_{\mathrm{cum}}(x,y,t)$ for~$t=0,\ldots,T$, where~$\widehat{V}_{\mathrm{cum}}(x,y,0)=\widehat{V}_0(x,y)$ represents the estimated initial residual voltage.
Based on the interval constraint in Eq.~(\ref{eq_vcum}), we formulate a differentiable spike-consistency loss.
For numerical optimization, we relax the physically admissible half-open interval to its closure and define the spike-consistency loss~$H_t$ at time~$t$ using hinge-type penalties~\cite{event_psf}:
\begin{equation}
\begin{aligned}
H_t(\widehat{V}_{\mathrm{cum}},S)
=
\sum_{x,y}
\Bigg[
&\max
\left(
0,\,
N(x,y,t)\phi
-
\widehat{V}_{\mathrm{cum}}(x,y,t)
\right)
\\
+
&\max
\left(
0,\,
\widehat{V}_{\mathrm{cum}}(x,y,t)
-
\left[N(x,y,t)+1\right]\phi
\right)
\Bigg].
\end{aligned}
\end{equation}
The first hinge term penalizes violations of the lower bound~$N(x,y,t)\phi$, whereas the second penalizes violations of the upper bound~$\left[N(x,y,t)+1\right]\phi$.
Accordingly, the per-pixel contribution to the spike-consistency loss becomes zero when
\begin{equation}
N(x,y,t)\phi
\leq
\widehat{V}_{\mathrm{cum}}(x,y,t)
\leq
\left[N(x,y,t)+1\right]\phi.
\end{equation}
The spike-consistency loss over the entire video sequence, including the initial time step, is then defined as
\begin{equation}
L_{\mathrm{spike}}(\widehat{V}_{\mathrm{cum}},S)
=
\sum_{t=0}^{T}
H_t(\widehat{V}_{\mathrm{cum}},S).
\end{equation}
Each term directly penalizes deviations of the estimated cumulative input voltage at the corresponding time step from the interval specified by the observed cumulative spike count.
The relationship between the physically admissible interval and the proposed spike-consistency loss is illustrated in Fig.~\ref{fig:spike-consistency_loss}.

The latent intensity sequence is recovered from the temporal differences of the estimated cumulative input voltage:
\begin{equation}
\widehat{I}(x,y,t)
=
\frac{
\widehat{V}_{\mathrm{cum}}(x,y,t)
-
\widehat{V}_{\mathrm{cum}}(x,y,t-1)
}{c},
\qquad t=1,\ldots,T.
\label{eq_I_recovery}
\end{equation}
To exploit the sparsity of the spatial and temporal gradients of the latent intensity sequence, we introduce three-dimensional total-variation~(TV) regularization~\cite{TV}:
\begin{equation}
L_{\mathrm{TV}}(\widehat{I})
=
\sum_{x,y,t}
\sqrt{
\left(\nabla_x\widehat{I}\right)^2
+
\left(\nabla_y\widehat{I}\right)^2
+
w_t\left(\nabla_t\widehat{I}\right)^2
},
\label{eq_tv_reg}
\end{equation}
where~$\nabla_{(\bullet)}$ denotes the gradient operator along the corresponding spatial or temporal direction, and~$w_t$ denotes the relative weight of the temporal component, with unit weights assigned to the spatial components.

We also incorporate a penalty to constrain the reconstructed intensity to its physically admissible range.
Specifically, let~$I_{\max}$ denote the upper bound on the latent intensity.
A sufficient condition for generating at most one spike at each pixel within one clock interval is~$cI_{\max}\leq\phi$.
When the maximum intensity is known, we use its calibrated value, provided that this condition is satisfied.
Otherwise, if~$c$ and~$\phi$ are known, we set~$I_{\max}=\phi/c$.
When these parameters are unavailable, we adopt a normalized representation by setting~$c=\phi=1$, yielding~$I_{\max}=\phi/c=1$.
In the normalized representation, the reconstructed intensity is expressed relative to the spike-generation threshold rather than in absolute physical units.

To encourage the reconstructed intensity to satisfy
\begin{equation}
0
\leq
\widehat{I}(x,y,t)
\leq
I_{\max},
\label{eq_I_constraint}
\end{equation}
we define a box-constraint penalty as
\begin{equation}
\begin{aligned}
L_{\mathrm{box}}(\widehat{I})
=
\sum_{x,y,t}
\Big[
\max\left(0,-\widehat{I}(x,y,t)\right)
+\max\left(0,\widehat{I}(x,y,t)-I_{\max}\right)
\Big].
\end{aligned}
\end{equation}
The overall objective function is defined as
\begin{equation}
L_{\mathrm{total}}(\widehat{V}_{\mathrm{cum}},S)
=
L_{\mathrm{spike}}(\widehat{V}_{\mathrm{cum}},S)
+
\lambda_{\mathrm{TV}}L_{\mathrm{TV}}(\widehat{I})
+
\lambda_{\mathrm{box}}L_{\mathrm{box}}(\widehat{I}),
\label{eq_L_total}
\end{equation}
where $\lambda_{\mathrm{TV}}$ and $\lambda_{\mathrm{box}}$ denote the weights of the TV regularization and box-constraint penalty, respectively.
Here, the cumulative input voltage~$\widehat{V}_{\mathrm{cum}}$ is the optimization variable, and the intensity sequence~$\widehat{I}$ used to evaluate the TV regularization and box-constraint penalty is calculated from $\widehat{V}_{\mathrm{cum}}$ according to Eq.~(\ref{eq_I_recovery}).

The estimated cumulative input voltage is initialized at the center of the physically admissible interval:
\begin{equation}
\widehat{V}_{\mathrm{cum}}^{(0)}(x,y,t)
=
\left[N(x,y,t)+\frac{1}{2}\right]\phi,
\qquad t=0,\ldots,T,
\end{equation}
where the superscript~$(0)$ denotes initialization.
This initialization yields~$\widehat{V}_0^{(0)}(x,y)=\phi/2$.
We use Adam~\cite{adam} to minimize the objective function~$L_{\mathrm{total}}$ in Eq.~(\ref{eq_L_total}).
The reconstructed intensity is calculated from the optimized cumulative input voltage and clipped to the range~$[0,I_{\max}]$ only after optimization.
This procedure enables physics-constrained spike-to-video reconstruction directly from the observed spike stream.

\section{Demonstrations}
We evaluated the proposed method using publicly available datasets comprising simulated spike streams with corresponding ground-truth~(GT) intensity sequences and real spike-camera recordings without GT.
The simulated data are used to quantitatively evaluate reconstruction accuracy against existing methods, whereas the real recordings are used to assess reconstruction quality under practical measurement conditions.
All reconstructions are implemented in PyTorch and performed on an NVIDIA GeForce RTX 3090 GPU.
The optimization variables are initialized as described in Section~\ref{inverse_problem} and optimized using Adam.
For all experiments, the learning rate is set to~0.005, the number of optimization iterations to~5,000, the temporal weight~$w_t$ in Eq.~(\ref{eq_tv_reg}) to~30, and the box-constraint penalty weight~$\lambda_{\mathrm{box}}$ in Eq.~(\ref{eq_L_total}) to~1.
All other Adam parameters are set to their default values.
The TV regularization weight~$\lambda_{\mathrm{TV}}$ in Eq.~(\ref{eq_L_total}) is adjusted according to the temporal window length, as described in the following subsections.

\subsection{Simulated spike streams}

For quantitative evaluation, we used the SREDS dataset~\cite{SSIR}, which contains spike streams synthesized from the REDS dataset~\cite{reds}.
The test set comprises 30~scenes at a spatial resolution of $1280\times720$~pixels.
We evaluated 22~GT frames from each scene, resulting in 660~reconstructed images.
Because the spike-generation parameters and intensity range are known for this dataset, we set~$I_{\max}=1$, $\phi=1$, and $c=0.4$, consistent with the simulation settings.
Following the temporal-window setting of Zhao~\emph{et al.}~\cite{SSIR}, we used~$T=41$ consecutive spike time steps for each target GT frame, comprising the target time step and 20~time steps on either side.
For this temporal window length, we used a TV regularization weight of~$\lambda_{\mathrm{TV}}=0.005$.
The intensity images corresponding to all 41~time steps were optimized jointly, but only the reconstructed center frame was evaluated against the corresponding GT image.
Reconstruction accuracy was measured using peak signal-to-noise ratio~(PSNR) and structural similarity index measure~(SSIM), for which higher values indicate better agreement with GT.
Reconstructing one 41-frame sequence at $1280\times720$~pixels took approximately 170~s.

\begin{figure}[t]
    \centering
    \begin{subfigure}[b]{0.31\linewidth}
        \centering
        \includegraphics[width=\linewidth]{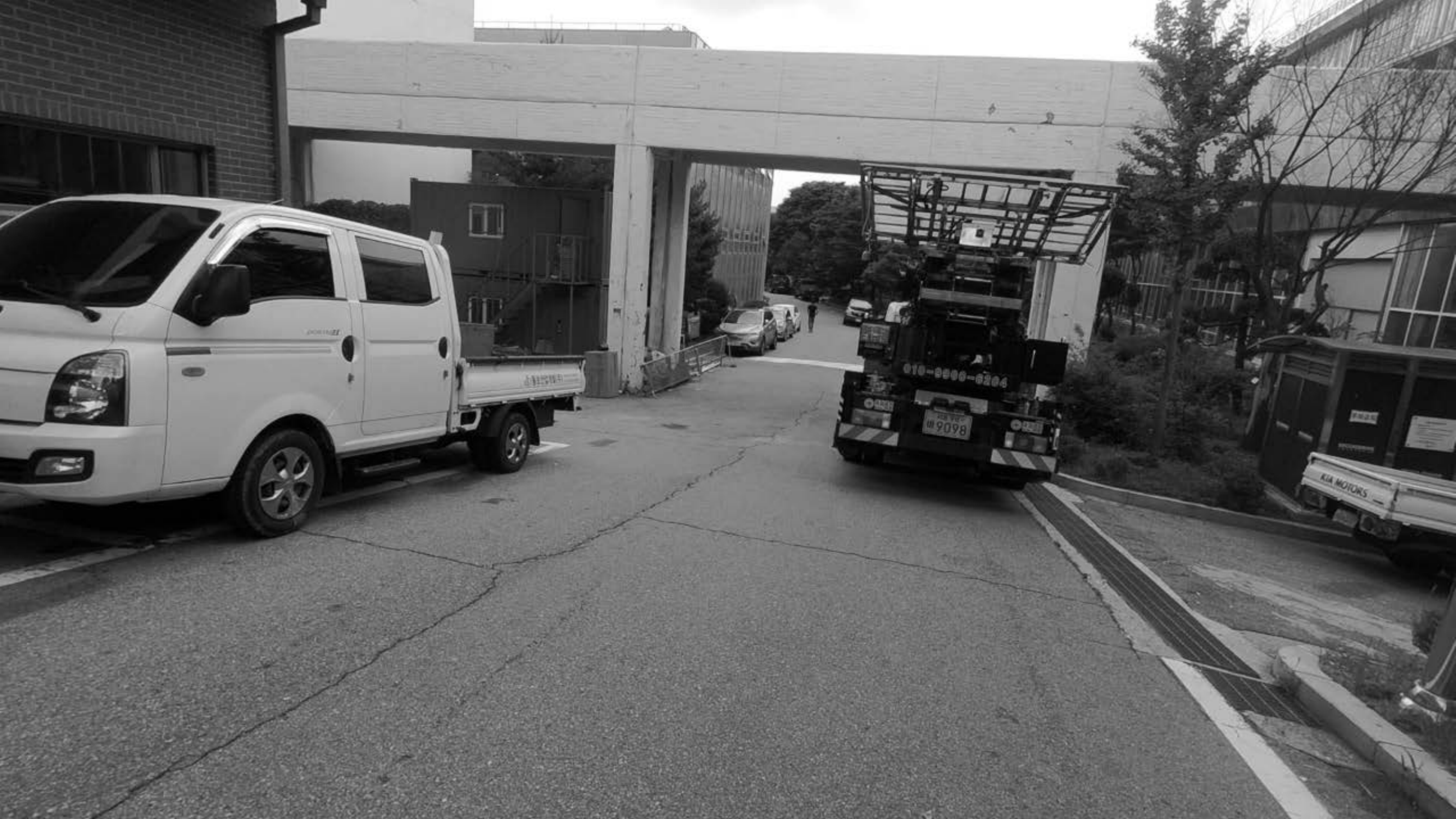}
        \caption{}
        \label{fig:sreds_gt_1}
    \end{subfigure}
    \hspace{0.005\linewidth}
    \begin{subfigure}[b]{0.31\linewidth}
        \centering
        \includegraphics[width=\linewidth]{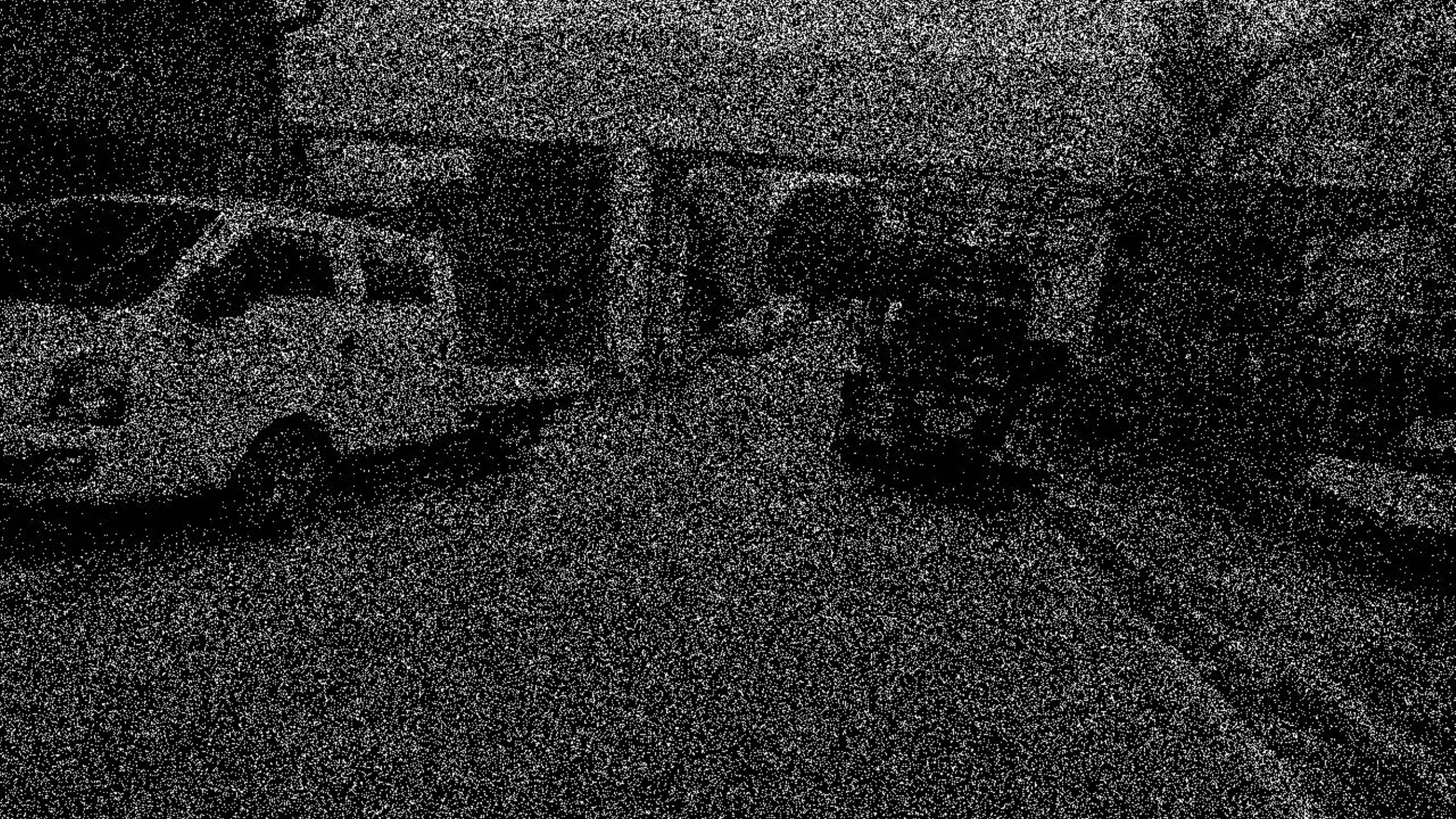}
        \caption{}
        \label{fig:sreds_spike_1}
    \end{subfigure}
    \hspace{0.005\linewidth}
    \begin{subfigure}[b]{0.31\linewidth}
        \centering
        \includegraphics[width=\linewidth]{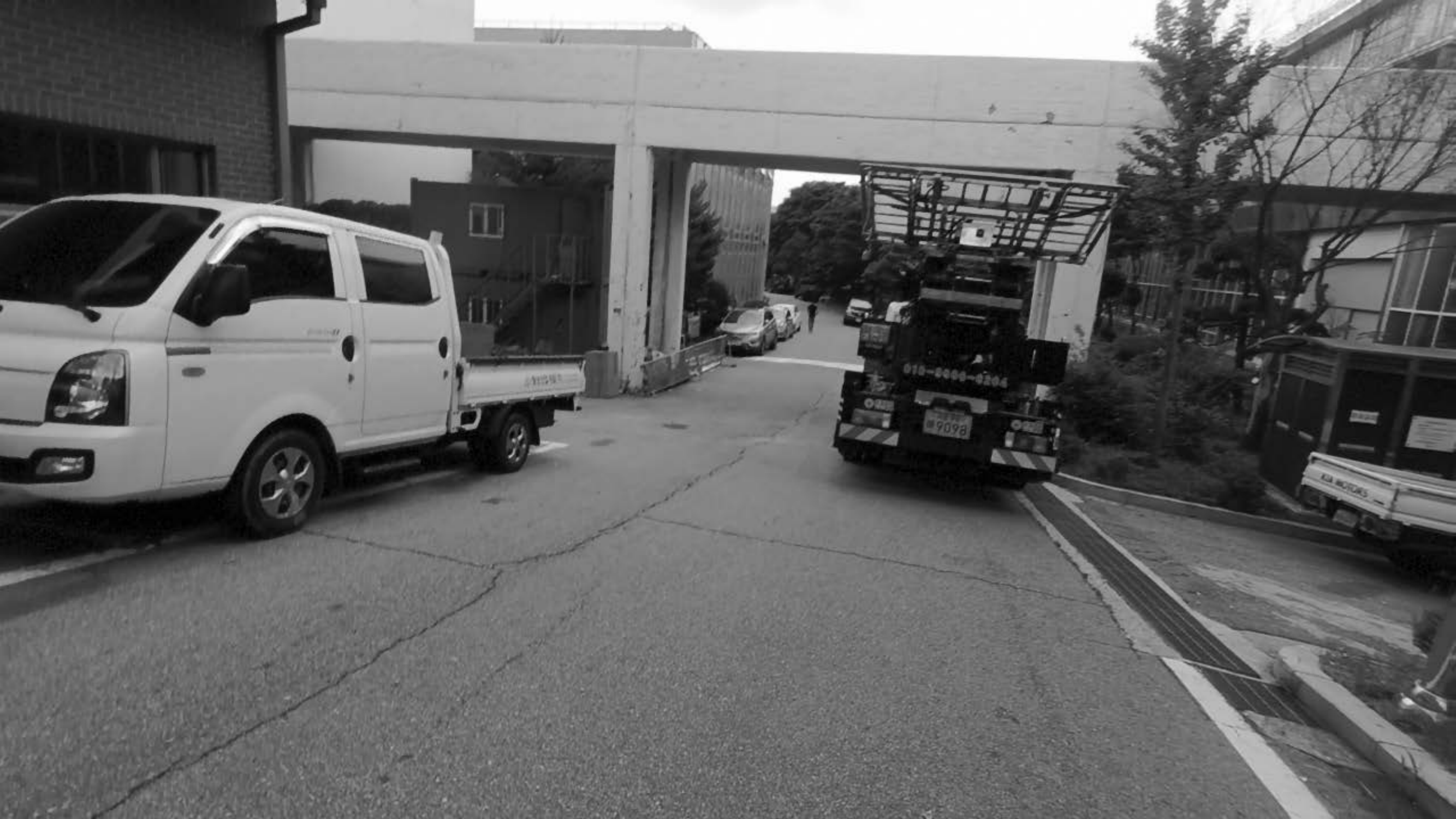}
        \caption{}
        \label{fig:sreds_reconstruction_1}
    \end{subfigure}

    \vspace{3mm}

    \begin{subfigure}[b]{0.31\linewidth}
        \centering
        \includegraphics[width=\linewidth]{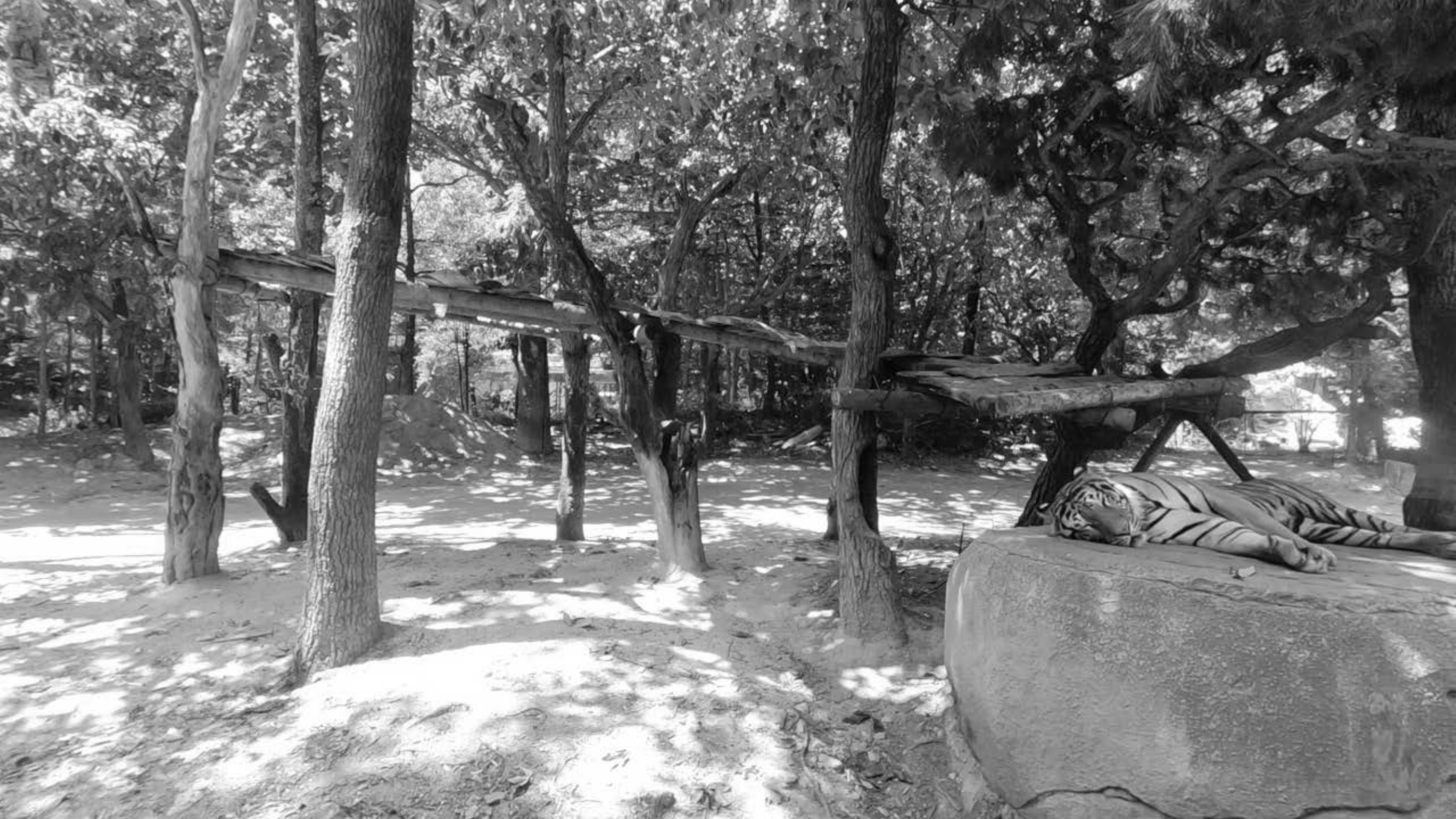}
        \caption{}
        \label{fig:sreds_gt_2}
    \end{subfigure}
    \hspace{0.005\linewidth}
    \begin{subfigure}[b]{0.31\linewidth}
        \centering
        \includegraphics[width=\linewidth]{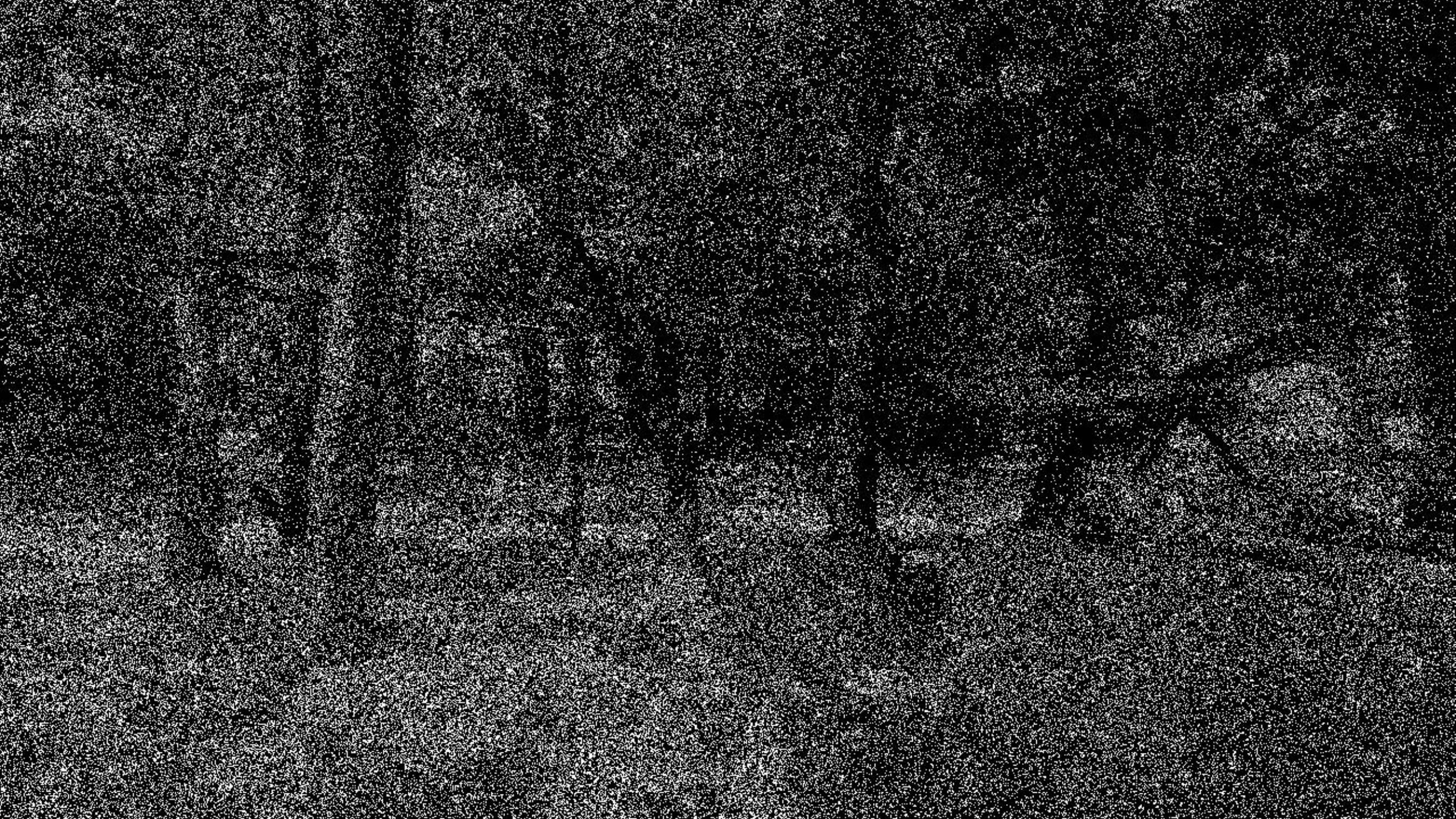}
        \caption{}
        \label{fig:sreds_spike_2}
    \end{subfigure}
    \hspace{0.005\linewidth}
    \begin{subfigure}[b]{0.31\linewidth}
        \centering
        \includegraphics[width=\linewidth]{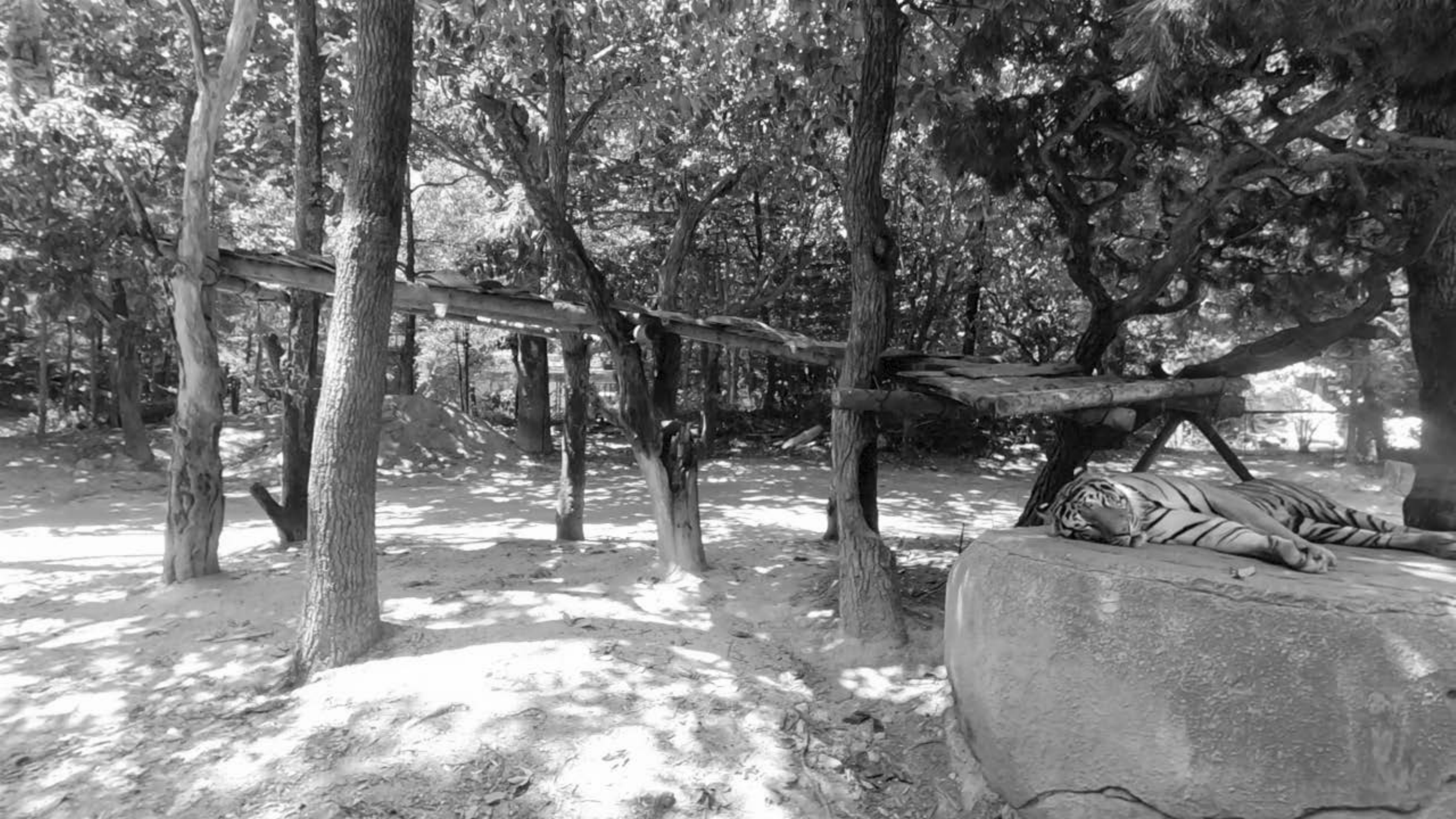}
        \caption{}
        \label{fig:sreds_reconstruction_2}
    \end{subfigure}

    \vspace{3mm}

    \begin{subfigure}[b]{0.31\linewidth}
        \centering
        \includegraphics[width=\linewidth]{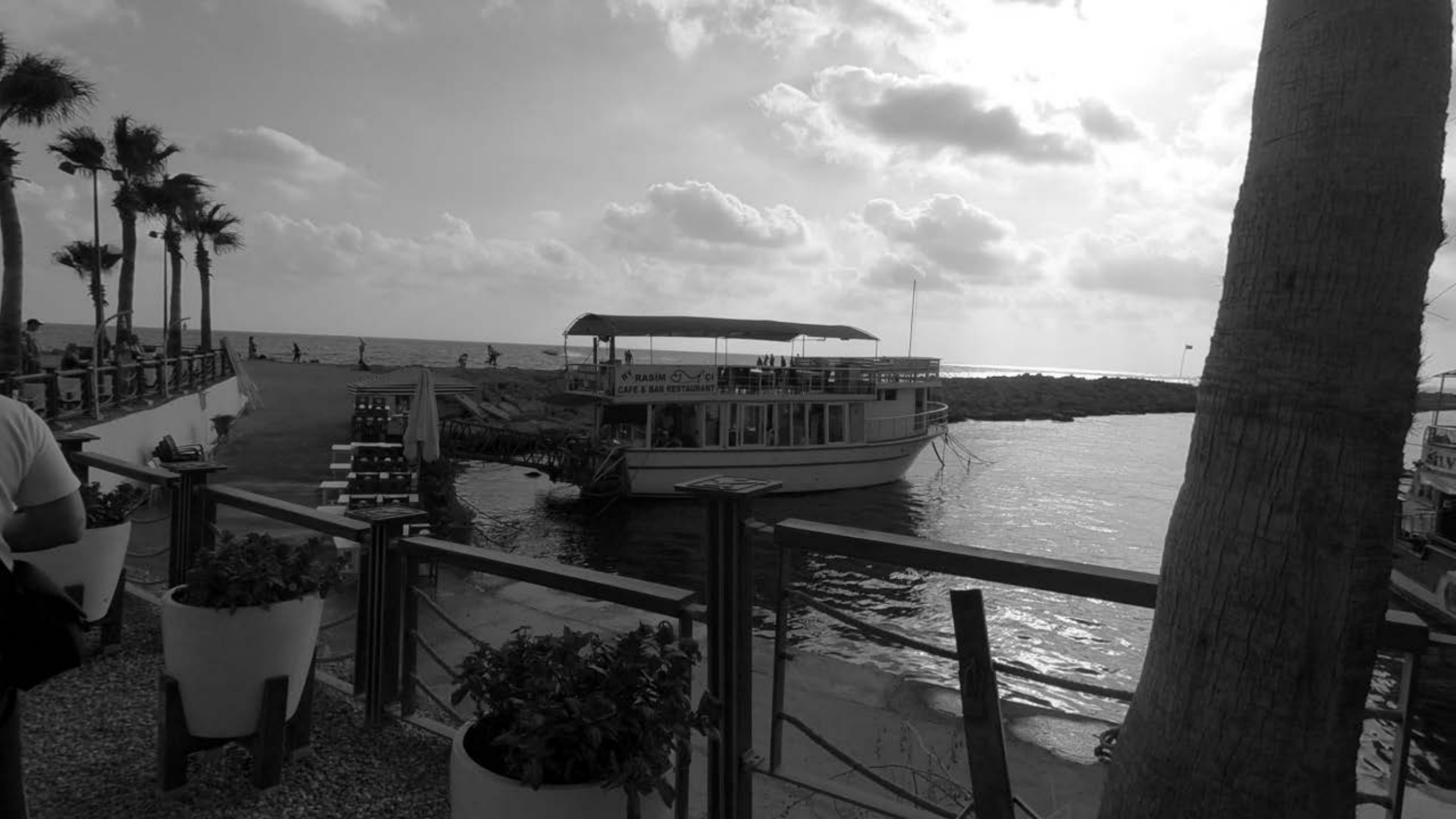}
        \caption{}
        \label{fig:sreds_gt_3}
    \end{subfigure}
    \hspace{0.005\linewidth}
    \begin{subfigure}[b]{0.31\linewidth}
        \centering
        \includegraphics[width=\linewidth]{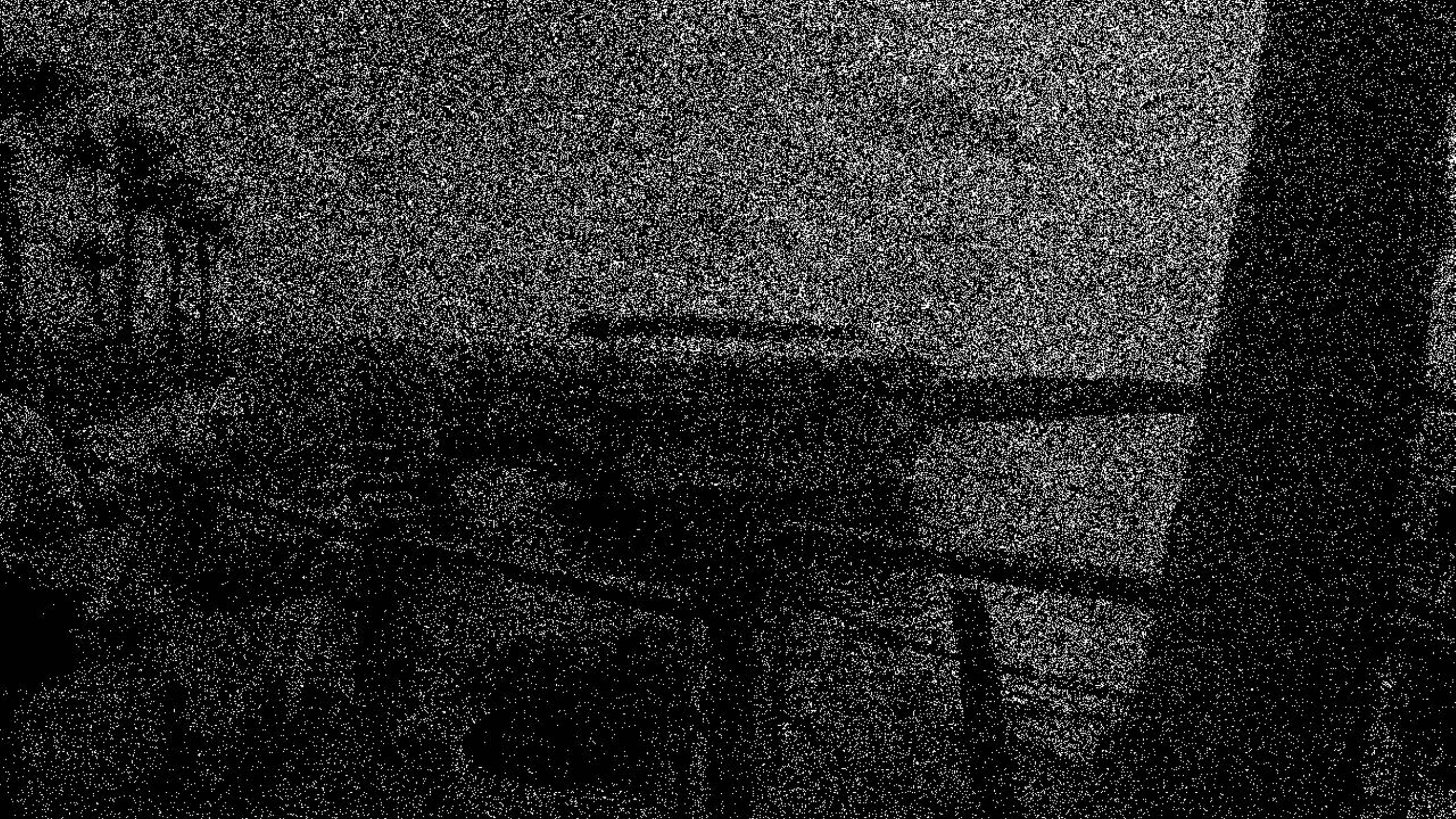}
        \caption{}
        \label{fig:sreds_spike_3}
    \end{subfigure}
    \hspace{0.005\linewidth}
    \begin{subfigure}[b]{0.31\linewidth}
        \centering
        \includegraphics[width=\linewidth]{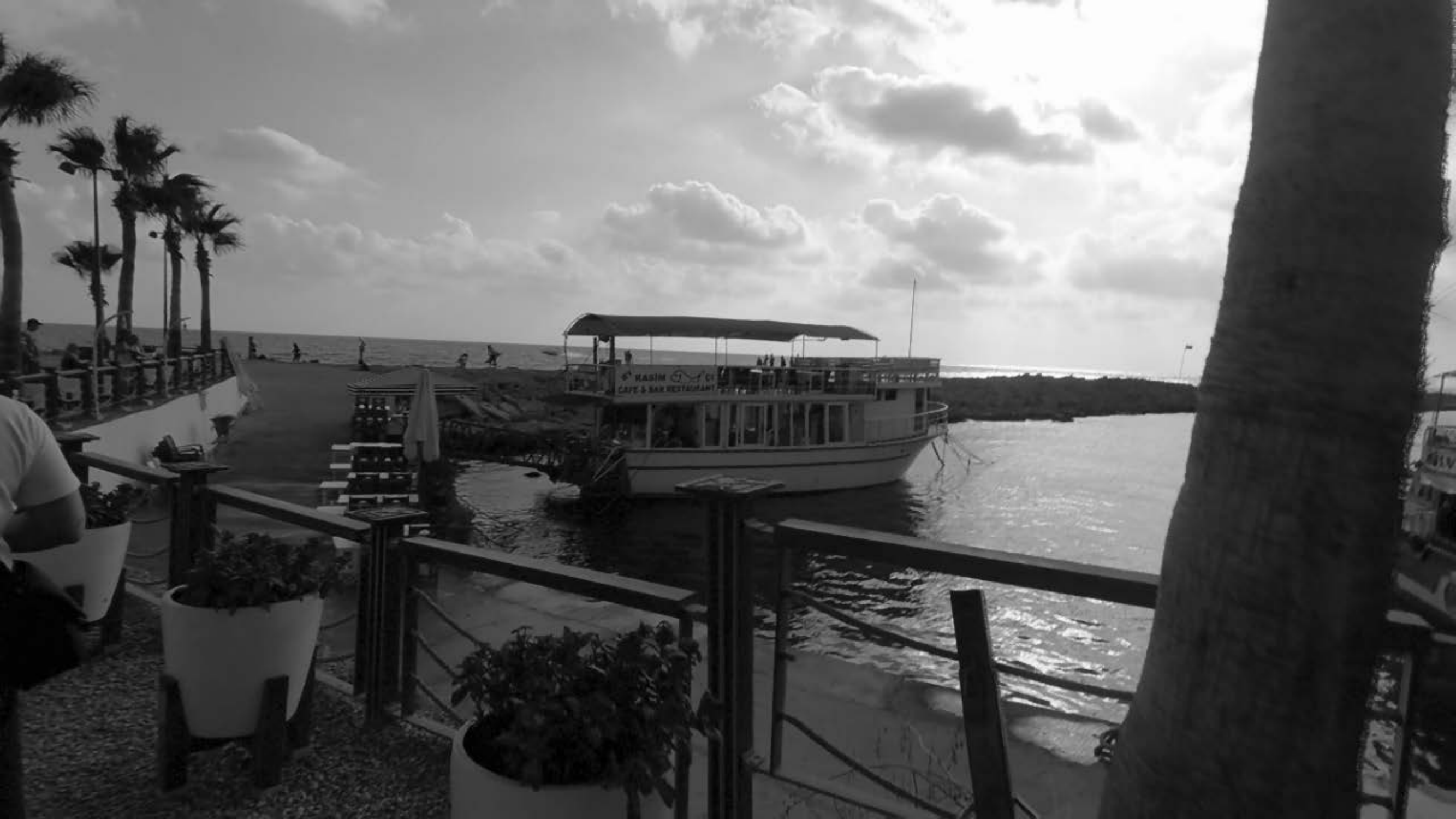}
        \caption{}
        \label{fig:sreds_reconstruction_3}
    \end{subfigure}

    \caption{
        Representative reconstruction results for three simulated spike sequences.
        Panels~\subref{fig:sreds_gt_1}, \subref{fig:sreds_gt_2}, and~\subref{fig:sreds_gt_3} show the GT intensity images, panels~\subref{fig:sreds_spike_1}, \subref{fig:sreds_spike_2}, and~\subref{fig:sreds_spike_3} show the corresponding observed spike frames, and panels~\subref{fig:sreds_reconstruction_1}, \subref{fig:sreds_reconstruction_2}, and~\subref{fig:sreds_reconstruction_3} show the reconstructed intensity images at the central~(21st) time step of each sequence.
        The reconstructed center frames are used for PSNR and SSIM evaluation against the corresponding GT images.
    }
    \label{fig:qualitative_results}
\end{figure}

Figure~\ref{fig:qualitative_results} presents representative reconstructed center frames alongside their GT images.
The proposed method recovers the main spatial structures and intensity distributions.
Table~\ref{tab:reconstruction_comparison} compares the PSNR and SSIM scores with the published results of existing spike-camera reconstruction methods reported by Zhao~\emph{et al.}~\cite{SSIR}.
As shown in Table~\ref{tab:reconstruction_comparison}, the proposed method achieves a PSNR of 35.1~dB, exceeding all the published baseline values listed in the table.
Its SSIM of 0.935 is also competitive with supervised methods, although it remains below the highest reported SSIM of 0.952 achieved by Spk2ImgNet.
These results demonstrate the effectiveness of direct physics-constrained spike-to-video reconstruction without offline training.

\begin{table}[htbp]
    \centering
    \caption{Quantitative comparison of spike-camera reconstruction methods on the SREDS dataset. Baseline PSNR and SSIM values are taken from Zhao~\emph{et al.}~\cite{SSIR}.}
    \label{tab:reconstruction_comparison}
    \renewcommand{\arraystretch}{1.15}
    \begin{tabular}{lccc}
        \hline
        Method & Reconstruction scheme & PSNR $\uparrow$ & SSIM $\uparrow$ \\
        \hline
        TFP~\cite{TFP_TFI}             & Training-free~(non-iterative)                & 28.0 & 0.687 \\
        TFI~\cite{TFP_TFI}             & Training-free~(non-iterative)                & 24.3 & 0.691 \\
        TFSTP~\cite{STP}               & Training-free~(non-iterative)               & 20.8 & 0.640 \\
        MAHTF~\cite{MAHTF}             & Training-free~(partially iterative)                & 31.6 & 0.904 \\
        Spk2ImgNet~\cite{spk2imgnet}   & Supervised                   & 34.4 & \textbf{0.952} \\
        SSIR~\cite{SSIR}               & Supervised                   & 32.9 & 0.922 \\
        \hline
        \textbf{Ours~(spike-consistency)} & Training-free~(iterative) & \textbf{35.1} & 0.935 \\
        \hline
    \end{tabular}
\end{table}

\subsection{Real spike-camera measurements}

We next evaluated the proposed method on real spike-camera recordings.
We used the Car, Fan, and Train sequences from recVidarReal2019~\cite{spikecv}, together with the Doll sequence~\cite{MAHTF}.
All four sequences have a spatial resolution of $400\times250$~pixels.
Because the physical values of~$c$ and~$\phi$ are unknown for these recordings, we adopted a normalized representation with $I_{\max}=1$ by setting $c=\phi=1$.
We used~$T=400$ consecutive spike time steps for each of the four real spike-camera sequences.
For this temporal window length, we used a TV regularization weight of~$\lambda_{\mathrm{TV}}=0.05$.
The intensity images corresponding to all 400 time steps were jointly optimized.
Reconstructing one 400-frame sequence at $400\times250$~pixels took approximately 180~s.

\begin{figure}[t]
    \centering

    \begin{subfigure}[t]{0.23\linewidth}
        \centering
        \includegraphics[width=\linewidth]{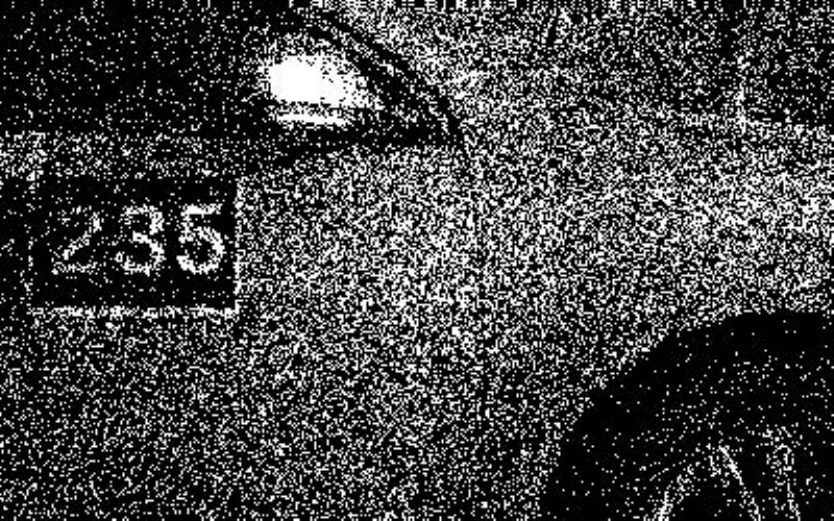}
        \caption{}
        \label{fig:car-spike}
    \end{subfigure}
    \hspace{0.005\linewidth}
    \begin{subfigure}[t]{0.23\linewidth}
        \centering
        \includegraphics[width=\linewidth]{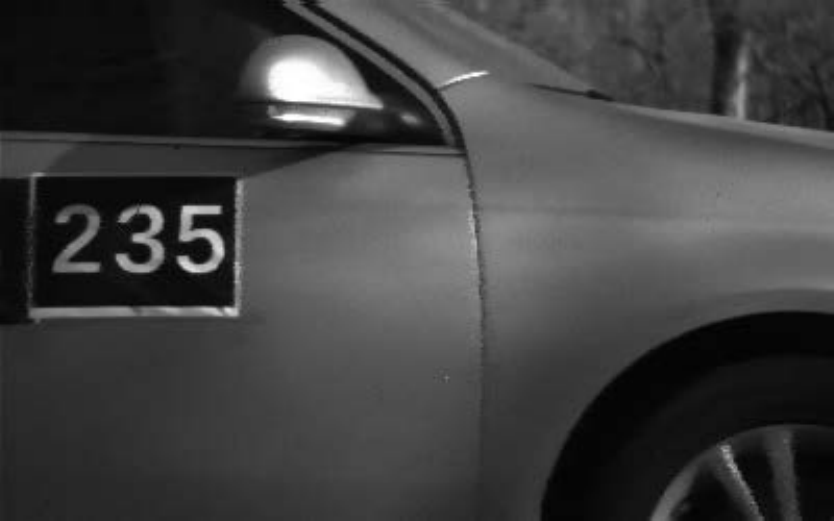}
        \caption{}
        \label{fig:car}
    \end{subfigure}
    \hfill
    \begin{subfigure}[t]{0.23\linewidth}
        \centering
        \includegraphics[width=\linewidth]{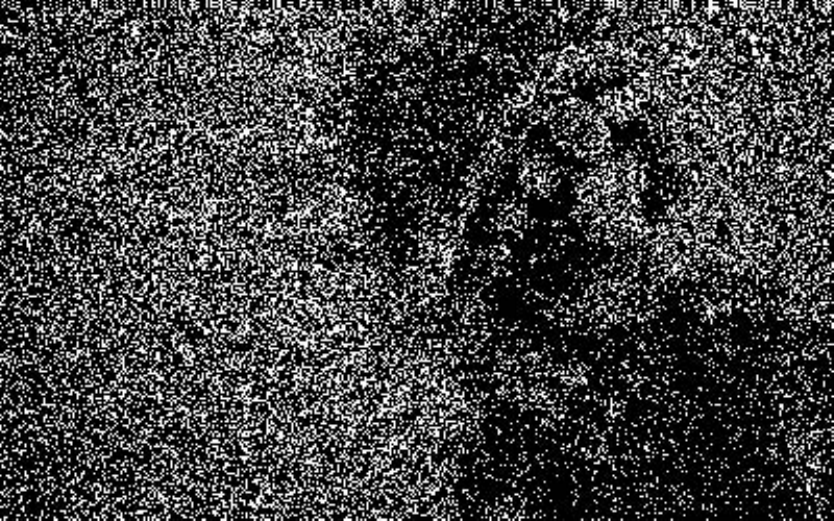}
        \caption{}
        \label{fig:doll-spike}
    \end{subfigure}
    \hspace{0.005\linewidth}
    \begin{subfigure}[t]{0.23\linewidth}
        \centering
        \includegraphics[width=\linewidth]{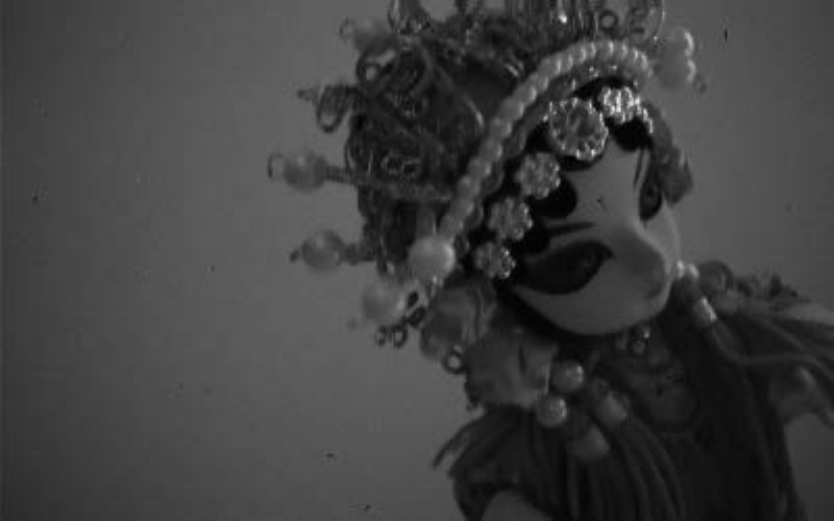}
        \caption{}
        \label{fig:doll}
    \end{subfigure}

    \par\vspace{3mm}

    \begin{subfigure}[t]{0.23\linewidth}
        \centering
        \includegraphics[width=\linewidth]{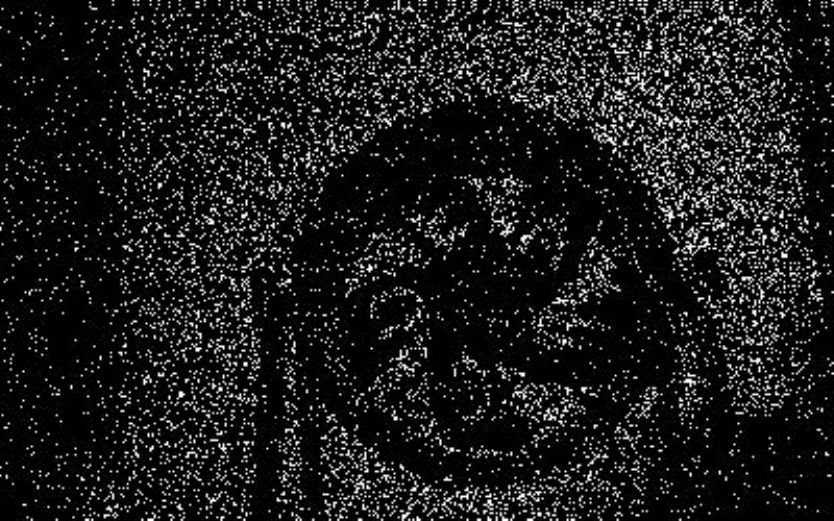}
        \caption{}
        \label{fig:fan-spike}
    \end{subfigure}
    \hspace{0.005\linewidth}
    \begin{subfigure}[t]{0.23\linewidth}
        \centering
        \includegraphics[width=\linewidth]{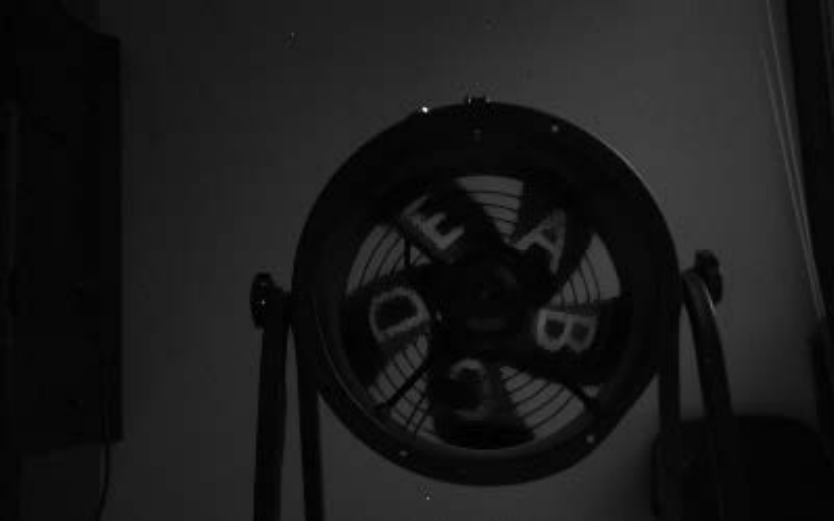}
        \caption{}
        \label{fig:fan}
    \end{subfigure}
    \hfill
    \begin{subfigure}[t]{0.23\linewidth}
        \centering
        \includegraphics[width=\linewidth]{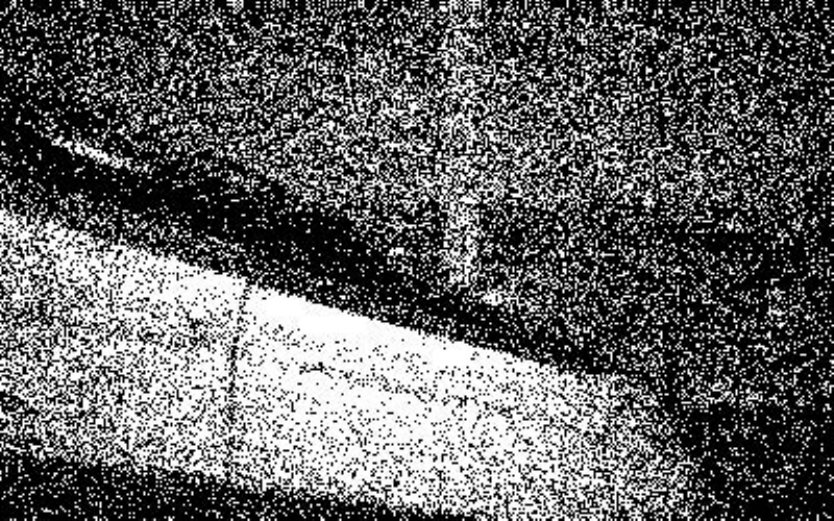}
        \caption{}
        \label{fig:train-spike}
    \end{subfigure}
    \hspace{0.005\linewidth}
    \begin{subfigure}[t]{0.23\linewidth}
        \centering
        \includegraphics[width=\linewidth]{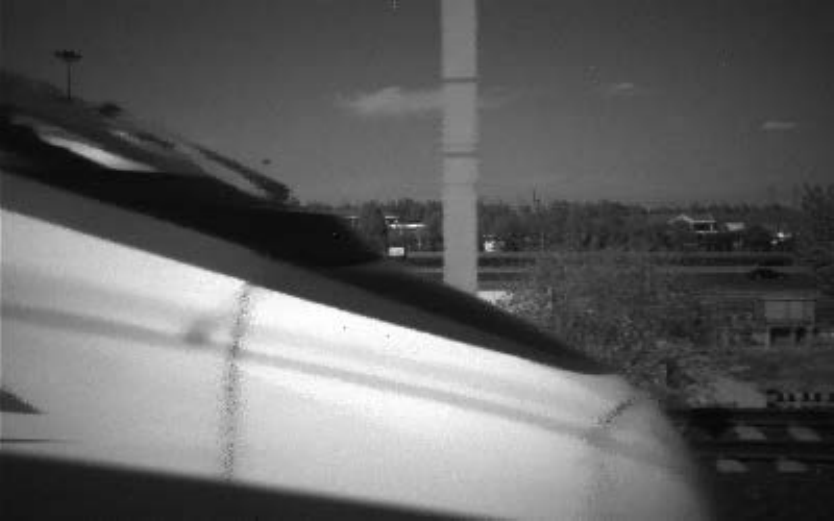}
        \caption{}
        \label{fig:train}
    \end{subfigure}

    \caption{
        Representative reconstruction results for four real spike-camera sequences.
        Panels~\subref{fig:car-spike}, \subref{fig:doll-spike}, \subref{fig:fan-spike}, and~\subref{fig:train-spike} show the observed spike frames, while panels~\subref{fig:car}, \subref{fig:doll}, \subref{fig:fan}, and~\subref{fig:train} show the corresponding reconstructed intensity images at time step~$t=200$ of each sequence~($T=400$).
        The corresponding spike and reconstructed intensity videos are provided in Visualization~1.
    }
    \label{fig:reconstruction_results}
\end{figure}

Figure~\ref{fig:reconstruction_results} presents representative observed spike frames and their corresponding reconstructed intensity images for the four real sequences.
The proposed method successfully reconstructs intensity images that clearly reveal the spatial structures of the observed scenes.
Visualization~1 presents the observed spike streams and reconstructed intensity videos for each of the four scenes.
High-quality intensity reconstruction is consistently achieved across all frames of each sequence.

In the absence of GT images, we assessed the reconstructed images using two no-reference measures: the natural image quality evaluator~(NIQE)~\cite{NIQE} and two-dimensional~(2D) entropy~\cite{2d_entropy}.
Lower NIQE values generally indicate better perceptual naturalness, whereas higher 2D entropy values indicate greater image information content, although the latter can also increase with noise.
The 2D entropy was computed from the joint distribution of each 8-bit grayscale pixel value and the mean of its eight neighboring pixel values, rounded to the nearest integer gray level, within a $3\times3$~neighborhood:
\begin{equation}
H_{\mathrm{2D}}
=
-\sum_{i,j}p_{ij}\log_2 p_{ij},
\end{equation}
where~$p_{ij}$ denotes the joint probability that the center pixel has gray level~$i$ and the rounded mean of its eight neighboring pixel values has gray level~$j$.
For each sequence, NIQE and 2D entropy were computed separately for each of the 400~reconstructed frames and then averaged over all frames.
To characterize the frequency of observed spikes, we also calculated the spike density~$\rho$ as
\begin{equation}
\rho
=
\frac{1}{WHT}
\sum_{x,y,t}S(x,y,t),
\end{equation}
where~$W=400$ and~$H=250$ denote the image width and height, respectively, and~$T=400$ denotes the number of time steps used in the calculation.

Table~\ref{tab:real_no_reference} summarizes the no-reference evaluation results and spike densities for the four real sequences.
The proposed method achieves an average NIQE of 6.83 and an average 2D entropy of 9.88.
Across the four sequences, 2D entropy increases with spike density, whereas NIQE shows no consistent trend.
Although intervals without spikes also constrain the accumulated intensity, fewer threshold crossings at lower spike densities may increase ambiguity in intensity reconstruction.
In such cases, TV regularization may play a greater role in determining the reconstructed intensity.
These results characterize the reconstructed images under different measurement conditions, although the absence of GT images prevents direct assessment of reconstruction accuracy.

\begin{table}[t]
    \centering
    \caption{
        No-reference assessment of the proposed method on real spike-camera recordings.
        NIQE and 2D entropy are averaged over all 400~reconstructed frames for each sequence.
        Lower NIQE indicates better perceptual naturalness, while higher 2D entropy indicates greater image information content.
    }
    \label{tab:real_no_reference}
    \begin{tabular}{lccc}
        \hline
        \textbf{Sequence} & \textbf{Spike Density} & \textbf{NIQE $\downarrow$} & \textbf{2D Entropy $\uparrow$} \\
        \hline
        Fig.~\ref{fig:car}   & 0.284 & 7.82 & 10.26 \\
        Fig.~\ref{fig:doll}  & 0.249 & 6.79 & 9.83 \\
        Fig.~\ref{fig:fan}   & 0.102 & 6.79 & 8.28 \\
        Fig.~\ref{fig:train} & 0.289 & 5.90 & 11.16 \\
        \hline
        \textbf{Average} & & \textbf{6.83} & \textbf{9.88} \\
        \hline
    \end{tabular}
\end{table}

\subsection{Discussion}

The reconstruction performance observed on simulated and real spike streams may reflect the complementary roles of the spike-consistency loss, the box-constraint penalty, and TV regularization.
The spike-consistency loss penalizes deviations of the estimated cumulative input voltage from the intervals determined by the observed spike stream.
Even when the estimated cumulative input voltage at each time step lies within its admissible interval, temporal differences can yield negative intensities or intensities exceeding~$I_{\max}$.
The box-constraint penalty discourages these violations during optimization, while TV regularization promotes sparsity in the spatial and temporal intensity gradients.
The resulting framework balances physical consistency and spatiotemporal regularity while reconstructing intensity videos directly from the observed spike stream without an intermediate intensity surrogate.

The proposed method reconstructs intensity videos directly from observed spike streams without requiring training datasets or pretrained reconstruction models.
However, this training-free formulation requires iterative optimization for each input sequence, resulting in considerable computational cost.
Furthermore, reconstruction quality and convergence depend on the learning rate and regularization weights, motivating the development of more efficient optimization strategies and adaptive parameter selection.

Another limitation is that the current deterministic forward model does not explicitly account for photon shot noise or sensor variations, such as pixel-dependent spike-generation thresholds.
Incorporating these effects into the physics-constrained formulation may further improve reconstruction robustness under practical measurement conditions.

\section{Conclusion}

In this study, we developed a physics-constrained, training-free method for spike-to-video reconstruction by directly incorporating interval constraints derived from the integrate-and-fire process.
To reconstruct the latent intensity sequence, the proposed method optimizes the cumulative input voltage sequence, including the unknown initial residual voltage, using a spike-consistency loss, a box-constraint penalty, and TV regularization.
This reconstruction does not rely on intermediate intensity surrogates or learned reconstruction models.
Comparisons with published results on the same publicly available simulated dataset showed that the proposed method outperformed the training-free baselines and achieved competitive performance with supervised baselines.
Demonstrations using publicly available real spike-camera recordings further showed the applicability of the proposed method to real measurements.

Future work will explore hybrid approaches combining physics-constrained optimization with learning-based methods to improve both computational efficiency and reconstruction accuracy.
Incorporating photon shot noise and pixel-dependent sensor variations into the forward model will also be important for enhancing the practical applicability of the proposed method.
These developments may broaden the applicability of the proposed framework to high-temporal-resolution imaging in robotic vision, surveillance, scientific imaging, and biomedical imaging.

\begin{backmatter}
\bmsection{Funding}~Japan Society for the Promotion of Science~(JP23K26567, JP23H05444, JP25K22227, JP26K24717); JST-FOREST~(JPMJFR2448); JST-ALCA-Next~(JPMJAN25F1); JST-ASPIRE~(JPMJAP26A5); JST-CRONOS~(JPMJCS26K7); Asahi Glass Foundation; SECOM Science and Technology Foundation.

\bmsection{Disclosures}~The authors declare no conflicts of interest.

\bmsection{Data availability}~Data may be obtained from the authors upon reasonable request.
\end{backmatter}
\bibliography{references}

\end{document}